\documentclass[aps,prx,nobibnotes,twocolumn,superscriptaddress,longbibliography]{revtex4-2}
\usepackage{amsfonts}
\usepackage{mathrsfs}
\usepackage{amsmath}
\usepackage{color}
\usepackage{natbib}
\usepackage{graphicx}
\usepackage{bm}
\usepackage{amssymb}
\usepackage{xspace}
\usepackage{epstopdf}
\usepackage{dcolumn}
\usepackage{multirow}
\usepackage[colorlinks=true, letterpaper=true, pdfstartview=FitV, linkcolor=blue, citecolor=blue, urlcolor=blue]{hyperref}
\usepackage{wrapfig}


\begin{document}
\title{All-Electrical Band-Edge-Driven Altermagnetic Spin Switching}

\author{Huanhuan Yang}
\thanks{These authors contributed equally to this work.}
\affiliation{Science, Mathematics and Technology (SMT) Cluster, Singapore University of Technology and Design, Singapore 487372, Singapore}

\author{Xiao Jiang}
\thanks{These authors contributed equally to this work.}
\affiliation{Division of Physics and Applied Physics, School of Physical and Mathematical Sciences, Nanyang Technological University, 21 Nanyang Link 637371, Singapore}

\author{Lili Xu}
\affiliation{Science, Mathematics and Technology (SMT) Cluster, Singapore University of Technology and Design, Singapore 487372, Singapore}

\author{Shibo Fang}
\affiliation{Science, Mathematics and Technology (SMT) Cluster, Singapore University of Technology and Design, Singapore 487372, Singapore}

\author{Pin Ho}
\affiliation{Institute of Materials Research and Engineering, Agency for Science, Technology and Research (A*STAR), Singapore 138634, Singapore}

\author{Haiyu Meng}
\affiliation{School of Physics and Optoelectronics, Xiangtan University, Xiangtan 411105, China}

\author{Guoqing Chang}
\email{guoqing.chang@ntu.edu.sg}
\affiliation{Division of Physics and Applied Physics, School of Physical and Mathematical Sciences, Nanyang Technological University, 21 Nanyang Link 637371, Singapore}

\author{Yee Sin Ang}
\email{yeesin\_ang@sutd.edu.sg}
\affiliation{Science, Mathematics and Technology (SMT) Cluster, Singapore University of Technology and Design, Singapore 487372, Singapore}

\begin{abstract}
Electrical control of spin is a central goal for low-power spintronic devices. Here, we introduce the concept of band-edge-driven spin-switching altermagnetism, in which the conduction band (CB) and valence band (VB) edges carry opposite altermagnetic spin textures, enabling spin switching by electrostatic gating without reversing the N\'eel vector. A four-band orbital-hybridization model establishes the conditions for this band-edge spin contrast, which is realized in the V$_2$Se$_2$O–Cr$_2$Se$_2$O altermagnetic van der Waals superlattice. Using first-principles calculations, we show that interfacial charge transfer reconstructs the band-edge orbital hybridization, thus establishing oppositely spin-split CB and VB edges, a feature absent in the parent compounds. Electrostatic gating selectively populates these spin-contrasting edges, reversing the spin polarization of the current along a given crystal axis. We further demonstrate pronounced anisotropic third-order spin transport governed by band and quantum geometry. These results establish band-edge-driven spin switching as a viable route to electrically programmable spin transport in altermagnets, opening a path toward low-power all-electrical altermagnetic spintronics.

\end{abstract}

\maketitle
\section{Introduction}

Altermagnets are promising for spintronics as they combine zero net magnetization with a nonrelativistic spin splitting of the electronic bands that alternates in sign across momentum space~\cite{Libor2022AM,Libor2022AM2,song2025altermagnets,BaiAFM2024,guo2025spin,jungwirth2026symmetry}. The compensated magnetic order brings the advantages of antiferromagnets, namely zero stray fields, terahertz spin dynamics, and robustness against external magnetic perturbations. The altermagnetic spin-split bands give rise to a wide range of spin-dependent phenomena such as tunneling magnetoresistance~\cite{shao2024antiferromagnetic,wang2026pentagonal,yang2025unconventional}, spin-polarized edge states~\cite{fang2026one}, magnetic proximity effects~\cite{Tongzhouproximity}, and nonlinear charge and spin photocurrents~\cite{Yang2026Nonlinear,Jiang2025,Yang2026AdvSci,FeiPRL2026}. Electrical control of altermagnetic spin transport has become a key objective for realizing low-power and reconfigurable spintronic devices. As the N\'eel vector couples only weakly to magnetic fields, as in conventional antiferromagnets, field-driven switching is difficult and energy demanding~\cite{baltz2018antiferromagnetic,jungwirth2016antiferromagnetic}. Recent advances have demonstrated several promising routes toward electrically controllable altermagnetism, including multiferroic coupling with switchable ferroic orders~\cite{Peng2025,huang2025spin,gong2026triply,Guo2026AltermagneticMultiferroics}, such as ferroelectricity~\cite{TongzhouNL,qihangFEAM2025,Sunwei.AS,sun2025proposing,peng2026sliding} and antiferroelectricity~\cite{TongzhouAFEAM}, as well as electrostatic modulation based on the Stark effect~\cite{zhang2024predictable,peng2025all,wang2025electric}. Device concepts built on such electrical control have also been proposed, including an altermagnetoelectric spin field-effect transistor \cite{Zhu2025Altermagnetoelectric} and and gate-switchable topological transport \cite{Chen2026GateSwitchable}. These approaches have significantly expanded the design space for electrically controllable altermagnetism.

\begin{figure*}[!t]
\includegraphics[width=1\textwidth]{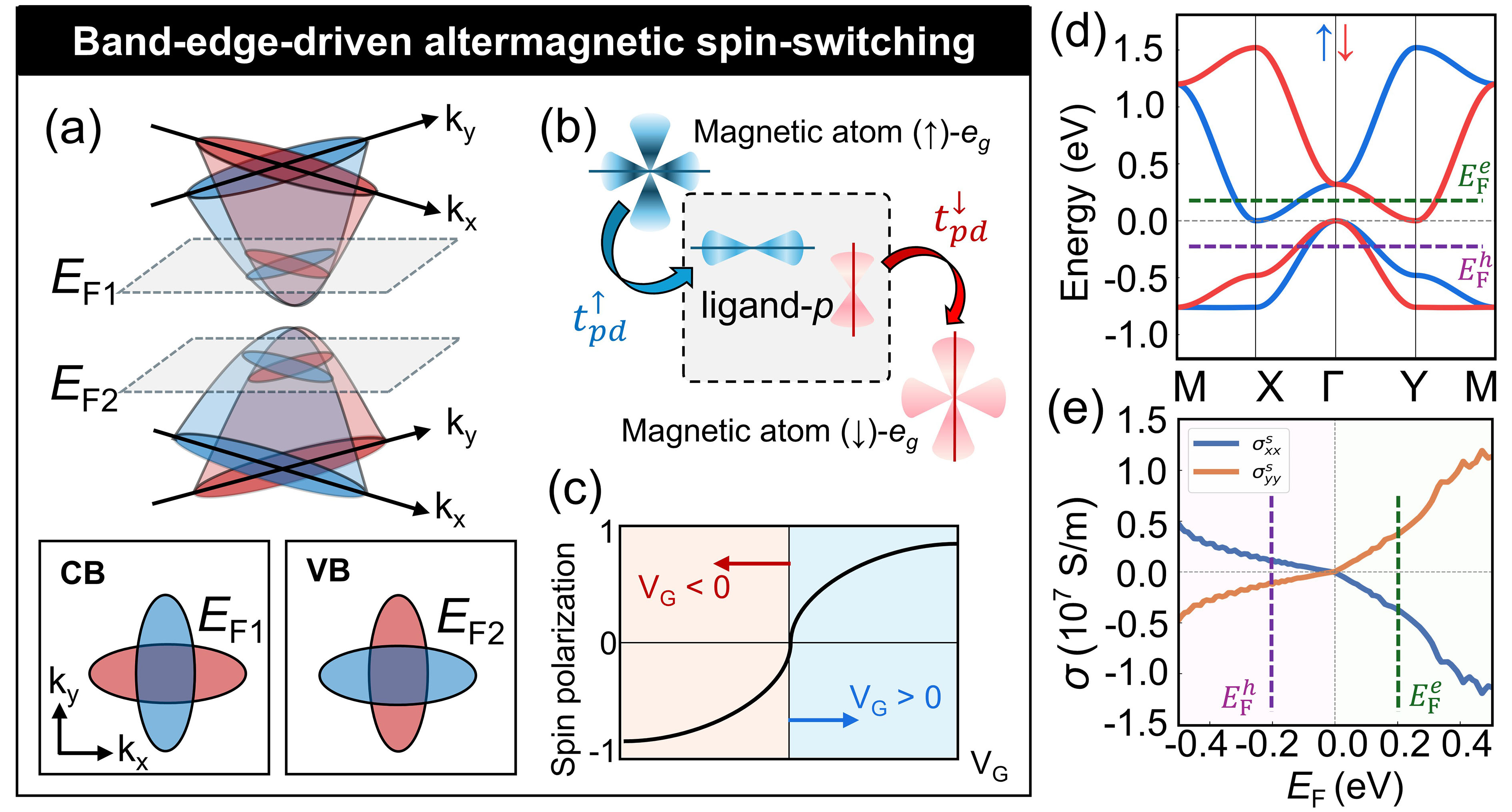}
\caption{\textbf{Concepts of band-edge-driven spin-switching altermagnetism and the four-band orbital-hybridization model.} (a) Momentum-space spin-switching characteristic of altermagnetism, producing spin-dependent Fermi contours in the conduction band and valence band. (b) Schematic illustration of ligand-mediated $e_g$–$p$–$e_g$ hybridization and (c) the resulting tunable spin polarization via field-effect Fermi level shifting. (d) Spin-resolved band structure of the four-band orbital-hybridization model, with the electron- and hole-doped Fermi levels indicated by green and purple dashed lines, respectively. (e) Corresponding Fermi-level-dependent first-order spin conductivity, demonstrating spin switching through carrier occupation without changing the magnetic symmetry or N\'eel vector.}
\label{Figure 1}
\end{figure*}

An alternative route toward all-electrical spin control is to engineer the band structure so that the two band edges carry opposite spins, as in spin-gapless semiconductors (SGSs)~\cite{WXL2008,wang2020spin,wang2018recent}. In an SGS where a spin-up conduction band (CB) touches a spin-down valence band (VB), electron doping and hole doping populate carriers of opposite spin. Because of the gapless nature of SGSs, a small shift of the Fermi level is sufficient to reverse the spin polarization of the current~\cite{AM.Wangxiaolin,smll.Wangxiaolin}. This band-edge-driven mechanism has made SGSs a versatile platform for spin-dependent phenomena~\cite{zhou2022disorder,wang2022multiple}. The essence of this mechanism, namely two band edges with opposite spins, can be readily mapped onto altermagnets -- if the electronic states around the CB and VB of an altermagnet carry opposite altermagnetic spin textures, gating would then reverse the spin polarization of the current along a given crystal axis [Figure~\ref{Figure 1}(a)] without reversing the N\'eel vector.

\setlength{\abovecaptionskip}{0pt}
\setlength{\belowcaptionskip}{0pt}

In this work, we introduce the concept of band-edge-driven spin-switching altermagnetism, in which the CB and VB edges carry opposite altermagnetic spin textures, so that electrostatic gating can reversibly switch the spin-polarized transport. Using a minimal four-band orbital-hybridization model, we derive the conditions required to achieve such a spin-switching mechanism, and identify the V$_2$Se$_2$O–Cr$_2$Se$_2$O \emph{altermagnetic van der Waals superlattice} as a material realization platform. First-principles calculations show that interlayer charge transfer from V to Cr reshapes the hybridization between transition-metal $d$ and ligand $p$ orbitals near the band edges, giving rise to the opposite altermagnetic spin textures between the CB and VB edges -- a feature absent in the parent compounds. Transport calculations confirm the gate-driven spin polarization reversal of the current along a given crystal axis. Band- and quantum-geometry-induced nonlinear transport \cite{PhysRevLett.133.106701} further shows reversible switching of the dominant carrier spin polarization by electrostatic gating, generating pronounced anisotropic third-order spin transport.  These findings establish band-edge-driven spin switching as a viable route to all-electrical control of spin transport in altermagnets, without switching the N\'eel vector, thus opening a path toward electrically reconfigurable altermagnetic spintronics.

\setlength{\abovecaptionskip}{0pt}
\setlength{\belowcaptionskip}{0pt}
\begin{figure*}[!t]
\includegraphics[width=1\textwidth]{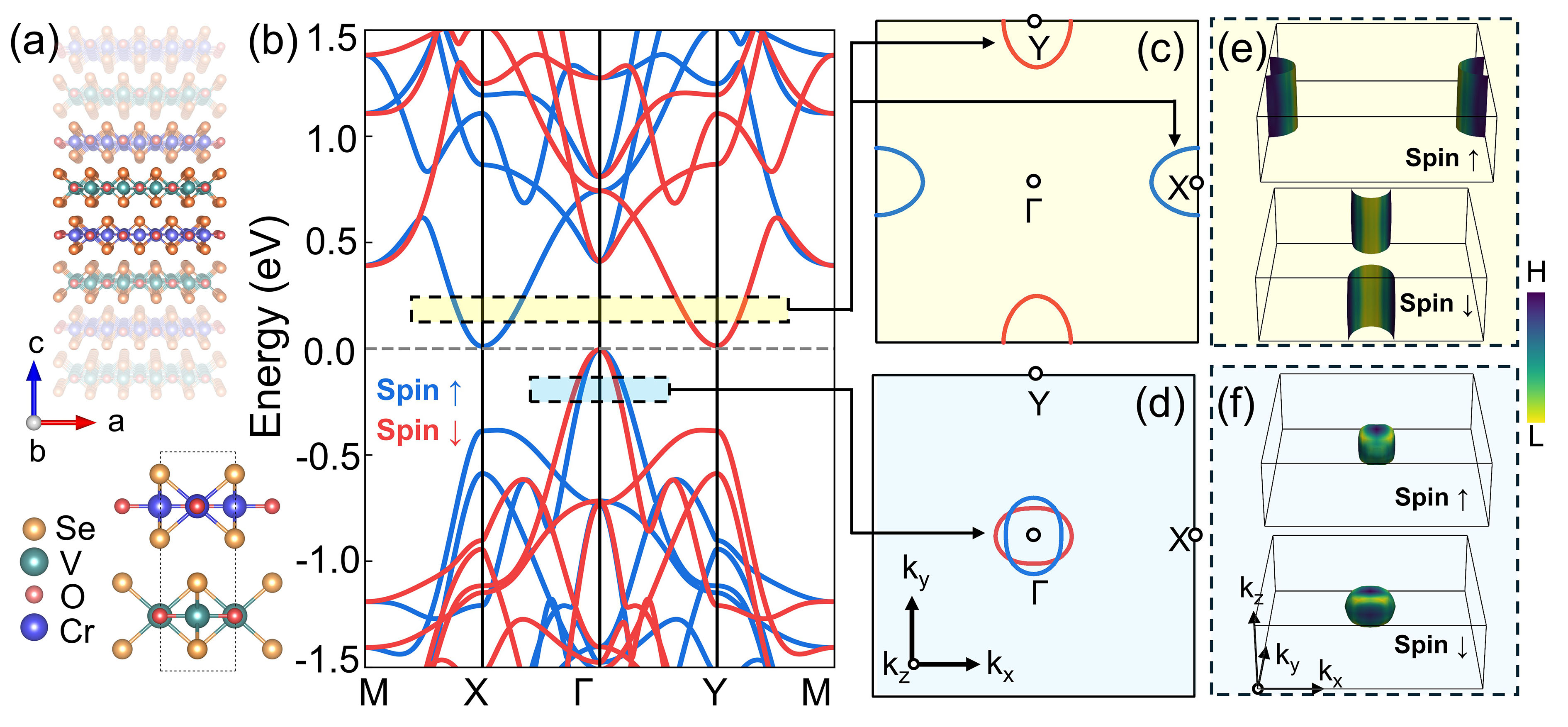}
\caption{\label{Fig2} \textbf{Momentum-space electronic structure in V$_2$Se$_2$O–Cr$_2$Se$_2$O altermagnetic van der Waals superlattice.} (a) Crystal structure, featuring a lattice constant of 3.93~\AA, and (b) its spin-resolved band structure along the high symmetry pathway. (c),(d) Constant-energy contours at $E-E_F=\pm0.2~\mathrm{eV}$ for the spin-up and spin-down channels. (e),(f) Corresponding Fermi surfaces colored by the magnitude of the Fermi velocity; the color bar denotes low-to-high velocity.}
\label{Figure 2}
\end{figure*}

\section{Results}
\subsection{Mechanism of Band-Edge-Driven Altermagnetic Spin Switching}

We now introduce the concept of band-edge-driven altermagnetic spin switching, in which electrostatic carrier doping reversibly switches the dominant spin polarization of transport carriers while preserving the momentum-dependent spin texture intrinsic to altermagnets.
Band-edge-driven spin-switching altermagnets host opposite altermagnetic spin textures near the VB maximum (VBM) and CB minimum (CBM) [Figure~\ref{Figure 1}(a)]. This is in contrast to conventional SGSs~\cite{WXL2008}, where the band-edge states are globally spin polarized by exchange splitting.
Electrostatic gating moves the Fermi level between the CB and VB [labeled $E_\text{F1}$ and $E_\text{F2}$, respectively, in Figure~\ref{Figure 1}(a)], which switches the altermagnetic spin texture of the transport carriers and the spin polarization of the current [Figure~\ref{Figure 1}(c)]. Such electrical control of altermagnetism originates from band-selective carrier occupation while retaining the spin-compensated nature of altermagnets.

Band-edge-driven spin switching requires three essential ingredients: (i) \textit{Symmetry-compatible spin-contrasting band edges}: the magnetic symmetry must permit
momentum-dependent altermagnetic spin splitting, while the valence- and conduction-band edges must support distinct spin-resolved carrier distributions capable of producing opposite transport polarizations; (ii) \textit{Orbital-dependent band-edge engineering}: orbital hybridization, charge transfer, and anisotropic hopping must establish the appropriate band-edge alignment and dispersions while preserving the underlying altermagnetic symmetry and (iii) \textit{Gate-accessible band-edge alignment}: the relevant band edges must remain sufficiently close in energy to allow electrostatic gating to selectively populate electron- or hole-like carriers. Importantly, opposite transport spin polarizations are not guaranteed by symmetry alone, but depend on the spin-resolved band velocities and carrier occupations near the corresponding Fermi surfaces.

To demonstrate the band-edge-driven altermagnetic spin-switching mechanism, we construct a minimal four-band hybridization model. The CBM and VBM are represented by two distinct orbital sectors coupled through symmetry-allowed orbital hybridization. The Hamiltonian takes the form:
\begin{equation}
\begin{aligned}
H(\mathbf{k})
&=
\begin{pmatrix}
H_{\uparrow}(\mathbf{k}) & 0 \\
0 & H_{\downarrow}(\mathbf{k})
\end{pmatrix},
\\
H_{\sigma}(\mathbf{k})
&=
\begin{pmatrix}
E_{c,\sigma}(\mathbf{k}) & V_{\sigma}(\mathbf{k}) \\
V_{\sigma}^{\dagger}(\mathbf{k}) & E_{v,\sigma}(\mathbf{k})
\end{pmatrix},
\end{aligned}
\label{eq:H}
\end{equation}
where $E_{c,\sigma}$ and $E_{v,\sigma}$ describe the conduction- and valence-band edges, respectively, and $\sigma= \uparrow,\downarrow$ denotes the spin index. Here, $V_{\sigma}$ denotes the symmetry-allowed orbital hybridization between the magnetic atom-$d$ and ligand-$p$ orbitals, where $t_{pd}^{\sigma}$ denotes the effective spin-dependent $p$–$d$ hopping amplitude in the model [Figure~\ref{Figure 1}(b)].

The minimal model captures the essential physics of band-edge spin-switching altermagnetism, as shown in Figure~\ref{Figure 1}(d).
The altermagnetic symmetry locks opposite spins to the symmetry-related $X$ and $Y$ valleys of the CB and imposes a $d$-wave spin splitting on the VB around $\Gamma$. At the same time, orbital hybridization reconstructs the band-edge electronic structure by tuning the relative alignment of the CB and VB edges without disrupting the underlying altermagnetic spin texture. Electrostatic gating then shifts the Fermi level between these spin-contrasting band edges, as indicated by the electron- and hole-doped Fermi levels in Figure~\ref{Figure 1}(d). The resulting change in carrier occupation reverses the spin conductivity along a fixed crystal direction [Figure~\ref{Figure 1}(e)], without changing the magnetic symmetry or N\'eel vector. The complete model and parameterization are provided in Part~I of the Supporting Information \cite{supp}. Symmetry-preserving parameter scans further reveal that the switching behavior is robust against variations
in orbital hybridization, but is sensitive to the band-edge hopping anisotropy. In particular, the hole-doped spin conductivity can change sign without
altering the symmetry-related band-edge locations, demonstrating that the transport reversal requires suitable orbital-dependent band dispersions rather than magnetic symmetry alone (see Part~I and Figure~S1 of the
Supporting Information \cite{supp}).

\setlength{\abovecaptionskip}{0pt}
\setlength{\belowcaptionskip}{0pt}
\begin{figure*}[!t]
\includegraphics[width=1\textwidth]{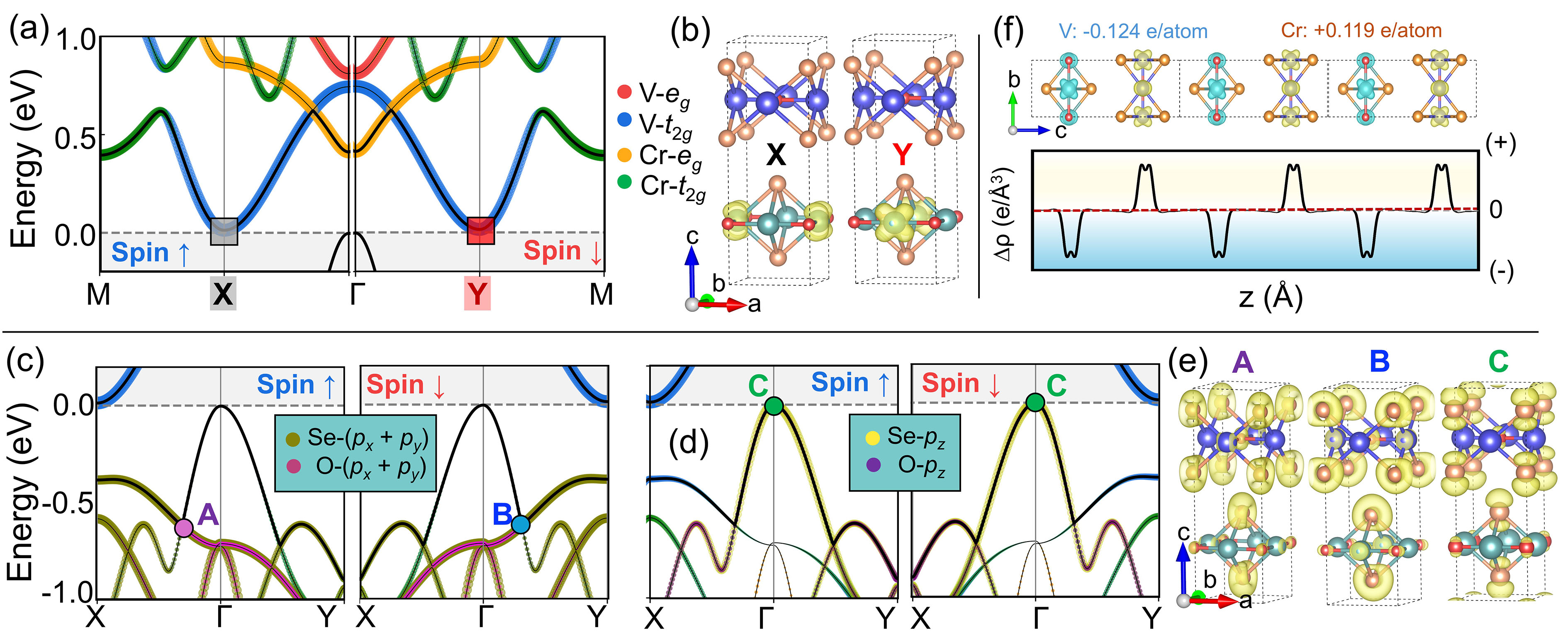}
\caption{\label{Fig3} \textbf{Electronic structure and orbital origin of altermagnetic spin-switching near Fermi level in V$_2$Se$_2$O–Cr$_2$Se$_2$O altermagnetic van der Waals superlattice.} (a) Orbital-resolved bands projected onto the \(e_g/t_{2g}\) orbitals of V/Cr atoms.
(b) Partial charge densities of the spin-split band-edge states at the \(X\) and \(Y\) valleys.
(c),(d) Ligand-orbital-resolved bands projected onto the in-plane \(p_x+p_y\) and out-of-plane \(p_z\) orbitals of Se/O atoms.
(e) Partial charge densities of the representative ligand-derived states A--C.
(f) Charge-density difference, planar-averaged charge redistribution, and Bader charge analysis, indicating interfacial charge transfer from V to Cr.}
\end{figure*}

\subsection{Material Realization in V$_2$Se$_2$O–Cr$_2$Se$_2$O: Altermagnetic van der Waals Superlattice}

We identify the V$_2$Se$_2$O–Cr$_2$Se$_2$O (VSO-CSO) \emph{altermagnetic van der Waals superlattice} as a material platform for realizing band-edge-driven spin switching~\cite{Ma2021,JunweiLiuPRX,jiang2025metallic,zhang2025crystal}. A van der Waals superlattice is a layered crystal in which different monolayers, denoted as A and B, alternate periodically along the stacking direction to form an ``ABAB$\cdots$'' sequence, and are held together by weak van der Waals forces~\cite{geim2013van,ren2022van}. Such superlattices can be grown as bulk single crystals~\cite{wu2019natural,devarakonda2020clean} or built artificially by layer-by-layer epitaxy~\cite{jin2021heteroepitaxial}, molecular intercalation~\cite{wang2018monolayer}, or rolling up bilayer heterostructures~\cite{zhao2021high}.
As illustrated in Figure~\ref{Figure 2}(a), the VSO-CSO superlattice crystallizes in the tetragonal space group $P4/mmm$, with an optimized in-plane lattice constant of 3.93 Å and a lattice mismatch of approximately 2\% between the constituent layers. The V and Cr sublattices exhibit antiparallel magnetic moments, as illustrated in Figure S2(a), consistent with the altermagnetic configuration considered in our calculations. Owing to its weak interlayer coupling, the electronic structure is essentially two-dimensional with negligible $k_z$ dispersion and remains nearly unchanged upon including spin-orbit coupling (see Figure~S2 and Part~II of the Supporting Information \cite{supp}). The tetragonal $P4/mmm$ structure provides a convenient crystallographic framework with symmetry-related \(X\) and \(Y\) valleys. Combined with the collinear altermagnetic order, the corresponding spin-space-group symmetry relates the opposite-spin electronic
dispersions through a fourfold spatial rotation. This makes the spin-valley correspondence and direction-dependent transport particularly transparent.
Nevertheless, $P4/mmm$ is not a necessary condition for band-edge-driven spin switching; the relevant magnetic symmetry and band-edge transport properties
must be examined for each candidate material.

The calculated electronic structure [Figure~\ref{Figure 2}(b)] satisfies all three conditions proposed above.
First, the CB minima lie at the symmetry-related \(X\) and \(Y\) valleys with opposite spins, while the VB maximum at \(\Gamma\) carries a $d$-wave spin texture of the opposite sign [Figures~\ref{Figure 2}(c) and \ref{Figure 2}(d)], consistent with the characteristic momentum-space spin texture of altermagnets.
Second, interfacial orbital hybridization reconstructs the band-edge electronic structure, giving the CBM and VBM opposite spin textures. Third, the resulting narrow band gap allows electrostatic gating to selectively populate either CB or VB, thereby enabling reversible switching of the dominant transport spin polarization.

The band-edge-driven spin switching directly manifests in the momentum-space distribution of transport carriers. As shown in Figures~\ref{Figure 2}(c)--\ref{Figure 2}(d), electrons and holes occupy distinct regions of momentum space and carry opposite spin textures. This spin-selective carrier distribution gives rise to markedly different spin-resolved Fermi-surface geometries [Figures~\ref{Figure 2}(e)--\ref{Figure 2}(f)]. Electrostatic gating thus naturally selects transport carriers with opposite spin character, leading to gate-tunable spin-polarized current along a specific crystal direction (see Section C below). The momentum-resolved spin-splitting distributions reveal that the opposite-spin band-edge characteristics do not require globally opposite spin splittings throughout the Brillouin zone. These characteristic distributions remain largely preserved under self-consistent electron and hole doping of ±0.1 e/u.c., indicating that electrical spin switching originates primarily from selective carrier occupation rather than a reversal of the underlying altermagnetic spin texture (see Figure~S3).

\setlength{\abovecaptionskip}{0pt}
\setlength{\belowcaptionskip}{0pt}
\begin{figure*}[!t]
\includegraphics[width=1\textwidth]{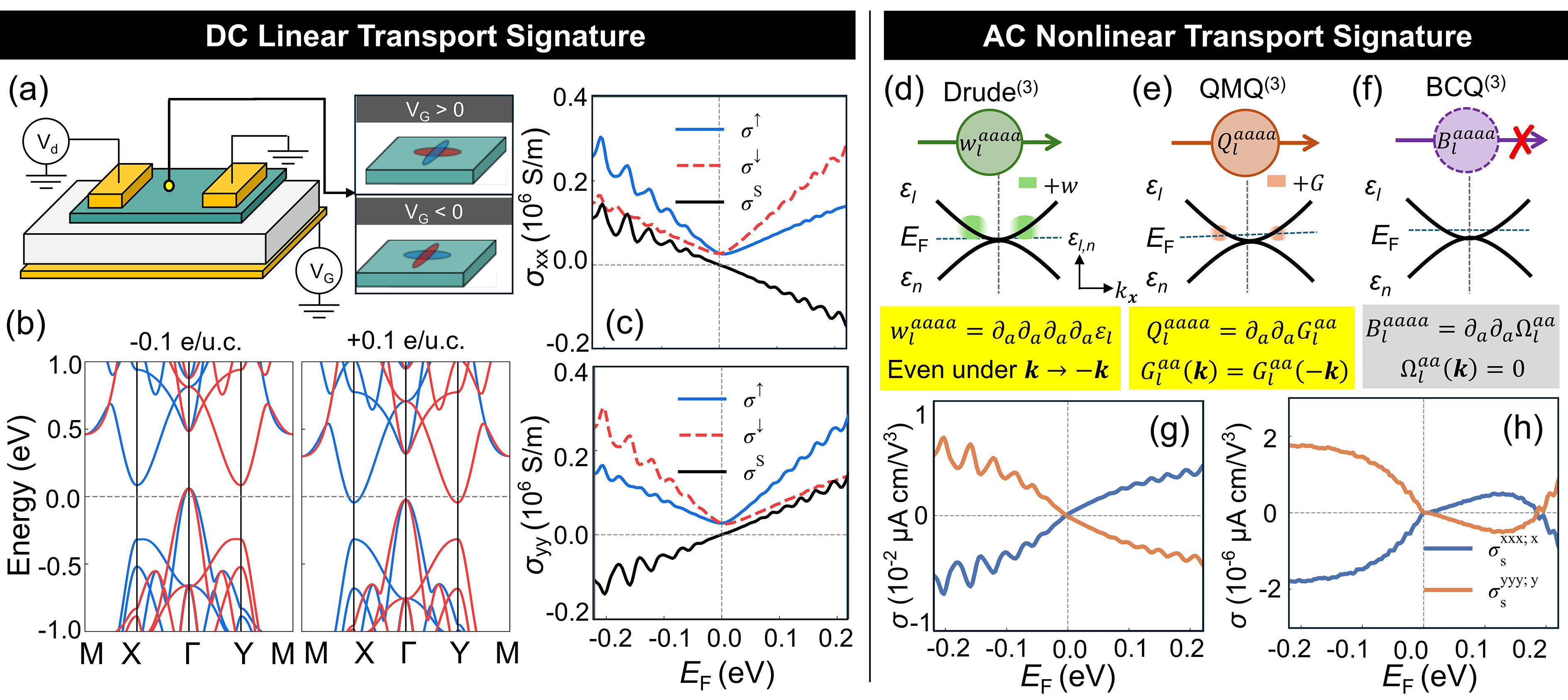}
\caption{\label{Fig4} \textbf{Electrical control of linear and nonlinear spin transport in the V$_2$Se$_2$O–Cr$_2$Se$_2$O superlattice.} (a) Schematic illustration of the dual-gate device geometry, where reversing the gate polarity switches the occupied spin-polarized band edge. (b) Spin-resolved band structures under electron and hole doping of $\pm0.1$ e/u.c., showing the electrically tunable spin switching near the Fermi level. (c) Gate-tunable spin-resolved longitudinal conductivities along the $x$ and $y$ directions, demonstrating electrically switchable and anisotropic linear spin transport. (d)–(f) Microscopic mechanisms of the third-order Drude, quantum-metric-quadrupole (QMQ), and Berry-curvature-quadrupole (BCQ) contributions, respectively. Symmetry forces the BCQ contribution to vanish, leaving the Drude and QMQ channels as the dominant sources of nonlinear spin transport.
(g),(h) Calculated Drude and QMQ contributions, respectively, to the third-order spin conductivity as functions of the Fermi energy, revealing gate-tunable nonlinear spin transport.}
\end{figure*}

To uncover the microscopic origin of the band-edge-driven spin switching effect, we analyze the orbital-resolved band-edge states in Figure~\ref{Fig3}. The key feature is an orbital-selective reconstruction of the low-energy electronic structure: the spin-polarized band edges are not formed by a single orbital manifold, but arise from the hybridization between transition-metal $d$ orbitals and ligand Se/O-$p$ orbitals. At the $X$ valley, the spin-up conduction-band edge is mainly associated with the V-$d_{yz}$ orbital, whereas the corresponding spin-down states at the $Y$ valley exhibit dominant V-$d_{xz}$ character [Figures~\ref{Fig3}(a)--\ref{Fig3}(b), Figures~S4 and ~S5]. Along the $X$--$\mathit{\Gamma}$ and $\mathit{\Gamma}$--$Y$ directions, these $d$-orbital states further hybridize with different ligand-$p$ components, involving primarily Se/O-$p_y,p_z$ and Se/O-$p_x,p_z$ orbitals, respectively [Figures~\ref{Fig3}(c)--\ref{Fig3}(e), Figures~S4 and ~S6]. The partial charge densities confirm this orbital-texture contrast, demonstrating that the band-edge-driven spin switching effect originates from orbital-hybridization-driven band-edge reconstruction rather than from a rigid spin splitting of identical orbital states.

More importantly, the charge-density difference, \(
\Delta \rho =
2\rho_{\mathrm{SL}}(\mathrm{VSO\text{-}CSO})
-\rho_{\mathrm{bulk}}(\mathrm{VSO})
-\rho_{\mathrm{bulk}}(\mathrm{CSO})
\), where SL denotes superlattice, reveals pronounced electron depletion around V atoms and accumulation around Cr atoms [Figure~\ref{Fig3}(f)]. Consistently, Bader charge analysis confirms interlayer charge transfer from V to Cr atoms.
This charge redistribution modifies the local crystal-field environment and shifts the relative energies of the transition-metal ($d$)-orbital manifolds, thereby reshaping their hybridization with ligand Se/O-($p$) states near the band edges. As a result, the low-energy orbital texture is reconstructed in momentum space, placing the CBM and VBM in momentum space regions with opposite spin textures.

We highlight that the band-edge spin-switching electronic structure is not an intrinsic property of the isolated V$_2$Se$_2$O \cite{Ma2021} and Cr$_2$Se$_2$O monolayers or their corresponding bulk phases \cite{PhysRevB.98.075132} (see Figures~S7 and S8), but emerges from interlayer-charge-transfer-driven orbital reconstruction in the van der Waals superlattice. The combined effect of charge transfer and orbital hybridization provides the microscopic mechanism for realizing band-edge spin-switching altermagnetism and lays the foundation for the electrically tunable spin transport and nonlinear spin responses discussed below.

\subsection{Gate-Programmable Spin Transport}

A defining transport consequence of band-edge-driven spin switching is gate-programmable carrier selection. Electrostatic gating shifts the Fermi level between oppositely spin-polarized band edges [Figure~\ref{Fig4}(a)], thereby reversibly switching the dominant spin polarization of low-energy transport carriers under electron and hole doping [Figure~\ref{Fig4}(b)]. This enables all-electrical control of spin-polarized transport in altermagnets without magnetic fields or N\'eel order reversal. For the doping levels of $\pm 0.1$ e/u.c. considered in Figure~\ref{Fig4}(b), the corresponding two-dimensional carrier density is estimated to be $6.5\times10^{13}$ cm$^{-2}$. Assuming a representative 10 nm HfO$_2$ gate dielectric with a relative permittivity of 20, this density corresponds to an ideal electrostatic voltage drop of approximately 5.9 V, providing an estimate of the gating conditions required for experimental realization.

\setlength{\abovecaptionskip}{0pt}
\setlength{\belowcaptionskip}{0pt}
\begin{figure}[!t]
\includegraphics[width=\columnwidth]{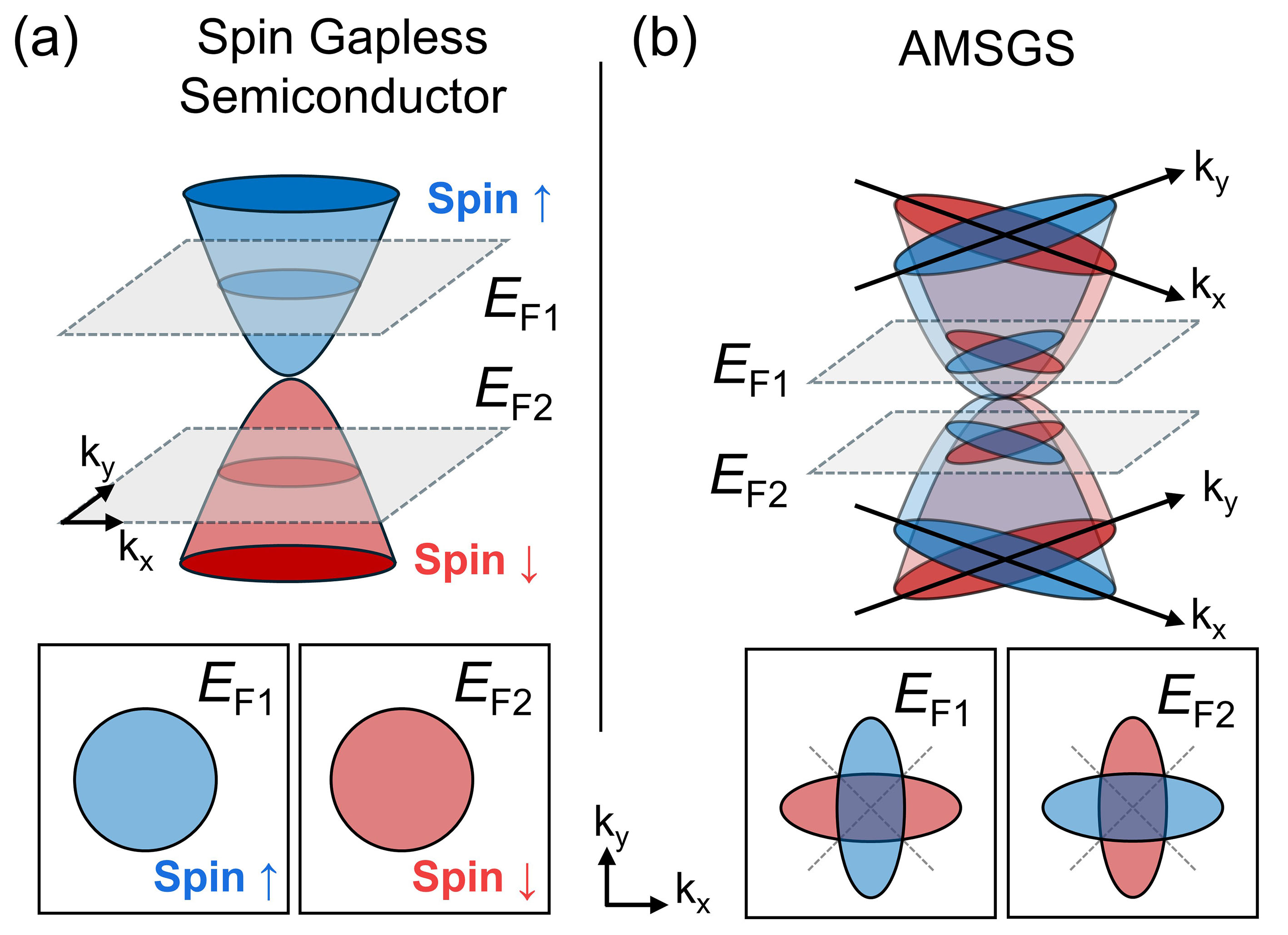}
\caption{\label{Fig5} {\textbf{Concept of altermagnetic spin-gapless semiconductors (AMSGSs).} (a) Conventional SGS, where a spin-up conduction band touches a spin-down valence band. (b) AMSGS, with $d$-wave conduction and valence bands of opposite sign. Lower panels show the spin-resolved constant-energy contours at $E_{\mathrm{F}1}$ and $E_{\mathrm{F}2}$.
Blue (red) denotes spin up (down), and dashed lines indicate spin-degenerate nodal directions.}}
\end{figure}

The first-order Drude response induced by band geometry exhibits pronounced spin-dependent anisotropy [Figure~\ref{Fig4}(c)]. This anisotropy follows from the underlying altermagnetic symmetry: while the total charge conductivity preserves the tetragonal crystal symmetry, each spin channel has reduced symmetry and therefore allows anisotropic longitudinal conductivity. The two spin channels are symmetry-related and exhibit reversed transport anisotropy (see detailed symmetry analysis in Part~III and Table~S1 of the Supporting Information \cite{supp}), leading to the characteristic relation $\sigma_{xx}^{s}=-\sigma_{yy}^{s}$, where $\sigma_{ij}^{s}=\sigma_{ij}^{\uparrow}-\sigma_{ij}^{\downarrow}$. The resulting transport spin polarization, defined as $\sigma_{ij}^{s}/(\sigma_{ij}^{\uparrow}+\sigma_{ij}^{\downarrow})$, ranges from $-34\%$ to $34\%$ within $E_F=\pm0.2~\mathrm{eV}$.

The band-edge-driven spin texture switching not only controls the linear Drude response [Figure~\ref{Fig4}(c)], but also produces leading odd-order nonlinear spin transport. Because the VSO-CSO superlattice preserves inversion symmetry $\mathcal{P}$ \cite{supp}, all second-order charge and spin responses \cite{PhysRevResearch.2.043081,Zhu2025MagneticGeometry} are symmetry-forbidden, making the third-order conductivity the leading nonlinear response. Under an applied electric field, $\mathbf{E}$, the third-order current is written as $j_d^{(3)}=\sigma_{abc;d}E^aE^bE^c$, where the conductivity tensor can be decomposed as \cite{PhysRevLett.133.106701}
\begin{equation}
\sigma_{abc;d}
=
\tau^3 W^{abc;d}
-\tau^2 B^{abc;d}
+\tau Q^{abc;d}
+\sigma_{\mathrm{AIC}}^{abc;d}.
\label{eq:sigma3}
\end{equation}
Here, $W^{abc;d}$, $B^{abc;d}$, $Q^{abc;d}$, and $\sigma_{\mathrm{AIC}}^{abc;d}$ denote the third-order Drude term, Berry-curvature-quadrupole (BCQ) term, band-renormalized quantum-metric-quadrupole (QMQ) term, and additional interband contributions, respectively, with relaxation-time scaling of $\tau^3$, $\tau^2$, $\tau$, and $\tau^0$ ($\tau=20$ fs is used throughout unless otherwise specified). The full expressions are provided in Part~IV of the Supporting Information \cite{supp}. This decomposition allows us to distinguish the conventional intraband contribution from quantum-geometric mechanisms associated with the hybridized band edges.

For the longitudinal third-order response $\sigma_{aaa;a}$, where $a$ denotes the Cartesian transport direction, the relevant contributions can be decomposed into three band-resolved channels: (i) the third-order Drude term $w_l^{aaaa}$; (ii) QMQ term $Q_l^{aaaa}$; and (iii) BCQ term $B_l^{aaaa}$, as schematically illustrated in Figures~\ref{Fig4}(d)--\ref{Fig4}(f). Here, $l$ labels the band index. Physically, $w_l^{aaaa}$ describes the nonlinear intraband dynamics of spin-polarized carriers selected by the band-edge spin switching [Figure~\ref{Fig4}(d)]. In contrast, $Q_l^{aaaa}$ originates from the quadrupolar distribution of the band-renormalized quantum metric \cite{Resta2011InsulatingState}, $G_l^{aa}$, defined as $G_l^{aa}=\sum_{n\neq l} A_{ln}^{a}A_{nl}^{a}/(\varepsilon_l-\varepsilon_n)$, where $A_{ln}^{a}=\langle l|r_a|n\rangle$ is the interband position matrix element between bands $l$ and $n$, and $\varepsilon_l$ is the corresponding band energy. Therefore, $G_l^{aa}$ measures the local quantum geometry generated by virtual interband mixing and becomes particularly pronounced near the hybridized band edges induced by orbital reconstruction [Figure~\ref{Fig4}(e)]. By contrast, $B_l^{aaaa}$ is absent for the longitudinal response because the Berry curvature satisfies $\Omega_l^{aa}=0$ by antisymmetry, which eliminates the corresponding quadrupolar contribution to $\sigma_{aaa;a}$ [Figure~\ref{Fig4}(f)]. As a result, both the third-order Drude and QMQ channels are symmetry-allowed for the longitudinal response, whereas the BCQ contribution is forbidden (see Table S2 of the Supporting Information \cite{supp}). The calculated conductivities nevertheless show that the third-order Drude response is the dominant contribution, with a magnitude substantially larger than that of the QMQ channel [Figures~\ref{Fig4}(g)--\ref{Fig4}(h)]. The third-order Drude and QMQ contributions scale as $\tau^3$ and $\tau$, respectively, giving a relative magnitude proportional to $\tau^2$. At representative Fermi energies of ±0.1 eV, the estimated crossover relaxation times are below 0.5 fs, indicating that the Drude contribution dominates over a broad relaxation-time range.

The calculated third-order spin conductivities are shown in Figures~\ref{Fig4}(g)--\ref{Fig4}(h), and their spin-resolved components are given in Figure S9 of the Supporting Information \cite{supp}. Both the third-order Drude contribution [Figure~\ref{Fig4}(g)] and QMQ contribution [Figure~\ref{Fig4}(h)] exhibit strong Fermi-level dependence and pronounced transport anisotropy, satisfying $\sigma_{\mathrm{s}}^{xxx;x}=-\sigma_{\mathrm{s}}^{yyy;y}$.
Both contributions also change sign as the Fermi level crosses from the VB to the CB, which directly reflects the gate-induced redistribution of carriers between band edges with opposite spin textures. The nonlinear spin response thus provides a transport fingerprint of band-edge spin switching. To further assess the robustness of electrical spin switching, we calculated the linear and third-order Drude spin conductivities at electron and hole doping levels of ±0.1 e/u.c. using their respective self-consistent electronic structures. Both responses exhibit sign reversals upon switching the carrier type, confirming that the proposed mechanism persists beyond the rigid-band approximation (see Table S3 of the Supporting Information \cite{supp}).

\section{Discussion}

We remark that the band-edge spin switching mechanism points to a potential class of \emph{altermagnetic spin-gapless semiconductors} (AMSGSs), in which conduction and valence bands with contrasting altermagnetic spin textures touch at the Fermi level. Such an AMSGS may be viewed as the altermagnetic counterpart of a conventional spin-gapless semiconductor~\cite{WXL2008}, as illustrated in Figure~\ref{Fig5}(a). Unlike conventional spin-gapless semiconductors, where the conduction and valence bands are characterized by opposite spin polarizations, the proposed AMSGS exhibits momentum-dependent altermagnetic spin splitting in both band edges [Figure~\ref{Fig5}(b)]. In particular, the conduction and valence band edges share the same $d$-wave symmetry but exhibit opposite spin-splitting patterns. Consequently, electrostatic gating across the band-touching point can modify the carrier occupation and potentially reverse the spin conductivity without changing the magnetic order. This configuration represents the spin-gapless limit of the band-edge-driven spin-switching mechanism demonstrated in this work. Interfacial charge transfer, orbital hybridization, and strain may provide possible routes to engineer the band-edge alignment and realize such AMSGS states.

Finally, we note that the band-edge-contrasting altermagnetic spin texture is also present in $\alpha$-MnTe \cite{FeiPRL2026}, but its larger band gap substantially increases the energy cost for carrier switching. This aspect further highlights the practical advantages of the VSO-CSO superlattice for potential application in energy-efficient spintronic devices.

\section{Conclusion}
In summary, we have introduced band-edge spin-switching altermagnetism as a carrier-controlled altermagnetic regime in which electrostatic gating selects between oppositely spin-polarized band edges. In this mechanism, symmetry defines the spin polarization, orbital hybridization defines the band-edge electronic structure, and electrostatic gating defines the transport carrier. These three aspects jointly establish the physical mechanism of the band-edge-driven altermagnetic spin-switching effect.
The four-band model shows that orbital hybridization can give the CB and VB extrema opposite altermagnetic spin textures, and first-principles calculations illustrate that interlayer charge transfer drives this reconstruction in the V$_2$Se$_2$O--Cr$_2$Se$_2$O altermagnetic van der Waals superlattice. This band-edge spin-switching effect enables gate-controlled reversal of the dominant transport spin polarization and generates sizable anisotropic third-order spin transport in V$_2$Se$_2$O--Cr$_2$Se$_2$O. Our results establish an all-electrical approach for altermagnetic spin manipulation circumventing the need for N\'eel vector reversal, thus opening a route towards electrically reconfigurable altermagnetic spintronics.
More broadly, the V$_2$Se$_2$O--Cr$_2$Se$_2$O altermagnetic van der Waals superlattice points to a largely unexplored way of engineering altermagnetism through interlayer interactions and provides a platform for designing layer-engineered altermagnets.

\par\vspace{1em}
\section{Experimental Section}
\textit{Density functional calculations.}
First-principles calculations based on Density Functional Theory (DFT) were performed using the Vienna \textit{Ab initio} Simulation Package (VASP)~\cite{PhysRevB.54.11169} with projector augmented wave (PAW) pseudopotentials~\cite{PhysRevB.50.17953}. A plane-wave energy cutoff of 500~eV was employed. The exchange-correlation functional was treated within the generalized gradient approximation (GGA) using the Perdew--Burke--Ernzerhof (PBE) parametrization~\cite{PhysRevLett.77.3865}. The interlayer van der Waals interactions were accounted for using the DFT-D3 dispersion correction scheme~\cite{Grimme2010DFTD3}. To describe the V $3d$ and Cr $3d$ electrons, GGA+$U$ calculations were performed using Dudarev's scheme~\cite{PhysRevB.57.1505} with $U=3.5$~eV and $J=0.0$~eV. The opposite spin character of the CB and VB edges is robust against the choice of the Hubbard $U$ parameters and the lattice constant (see Part V and Figure~S10 of the Supporting Information \cite{supp}). Structural relaxations were carried out using a $\Gamma$-centered $13\times13\times4$ $k$-point grid. Denser $25\times25\times9$ and $100\times100\times1$ $k$-point meshes were used for calculating the electronic structures and linear/nonlinear spin transport, respectively, to ensure well-converged results. The convergence criteria for the total energy and atomic forces were set to $10^{-6}$~eV and $10^{-3}$~eV/\AA, respectively.
\medskip

\noindent\textbf{Supporting Information}\par
Supporting Information is available from the Wiley Online Library or from the author.
\medskip

\noindent\textbf{Acknowledgments}\par
This work is supported by the Singapore Ministry of Education (MOE) Academic Research (AcRF) Tier 2 grant under the award number MOE-T2EP50125-0019 and the Kwan Im Thong Hood Cho Temple Early Career Chair Professorship. X. J. and G. C. are supported by the National Research Foundation, Singapore, under its Fellowship Award (No. NRFNRFF13-2021-0010) and its Competitive Research Programme (NRF-CRP32-2024-0003). P. Ho acknowledges the support of RIE2025 Manufacturing, Trade and Connectivity (MTC) Individual Research Grants (Grant No. M23M6c0101) and (Grant No. M24N7c0086), administered by A*STAR. Haiyu Meng is supported by the National Natural Science Foundation of China (Grant No. 12604593), the Scientific Research Fund of Hunan Provincial Education Department (Grant No. 25C0072), and the Provincial Natural Science Foundation of Hunan (Grant No. 2026JJ50371).
\medskip

\noindent\textbf{Conflict of Interest}\par
The authors declare no conflict of interest.
\medskip

\noindent\textbf{Data Availability Statement}\par
The data that support the findings of this study are available from the corresponding
author upon reasonable request.
\medskip

\noindent\textbf{Code Availability Statement}\par
The code for linear/nonliear spin transport in this study is available upon reasonable request.
\medskip

\noindent\textbf{Keywords}\par
altermagnetism, van der Waals superlattice, heterostructures, nonlinear spin transport, density functional theory simulations, spintronics

\bibliography{arXiv_manuscript}
\nocite{}
\end{document}